\documentclass[conference]{IEEEtran}
\usepackage{amsmath,amssymb,bm}
\usepackage{booktabs}
\usepackage{algorithm}
\usepackage{algorithmic}
\usepackage{array}
\usepackage[table]{xcolor}
\usepackage{graphicx}
\usepackage{capt-of}
\usepackage{placeins}
\usepackage{cite}
\newcommand{\E}{\mathbb E}
\newcolumntype{C}[1]{>{\centering\arraybackslash}p{#1}}
\title{When Do Phase Keys Erase Modulation Fingerprints?}

\author{
\IEEEauthorblockN{Zexin~Fang\IEEEauthorrefmark{1}, Bin~Han\IEEEauthorrefmark{1},
Shuangyang~Li\IEEEauthorrefmark{2}, and
Hans~D.~Schotten\IEEEauthorrefmark{1}\IEEEauthorrefmark{3}}
\IEEEauthorblockA{\IEEEauthorrefmark{1}RPTU University Kaiserslautern-Landau, Germany\\
\IEEEauthorrefmark{2}Technische Universit\"at Berlin, Germany\\
\IEEEauthorrefmark{3}German Research Center for Artificial Intelligence (DFKI), Germany}
}

\begin{document}
\raggedbottom
\setlength{\abovedisplayskip}{6pt plus 1pt minus 1pt}
\setlength{\belowdisplayskip}{6pt plus 1pt minus 1pt}
\setlength{\abovedisplayshortskip}{3pt plus 1pt minus 1pt}
\setlength{\belowdisplayshortskip}{4pt plus 1pt minus 1pt}
\maketitle
\begin{abstract}
Does hiding a signal behind random phase keys also hide its modulation
order? We study this for phase-shift keying (PSK) in a harmonic waveform
with tangent artificial noise (AN). We characterize the received-phase and
adjacent-subcarrier phase-difference probability density functions (PDFs)
and their peak heights and locations to reveal how modulation order, phase
keys, and AN affect modulation fingerprints. The peaks are broadened and
shifted, making the modulation order harder to identify. Reused keys can
preserve modulation fingerprints, especially in the differences, whereas
position-dependent and pseudorandom keys hinder their identification.
\end{abstract}

\section{Introduction}
Integrated sensing and communication (ISAC) shares wireless resources
between sensing and communication functions~\cite{liu2020isac}. However, the two
functions are inherently heterogeneous in their performance requirements:
sensing emphasizes estimation accuracy and detection reliability, whereas
communication emphasizes data rate and link reliability. This heterogeneity
makes the choice of the transmit waveform, and in particular the modulation
scheme, a central design issue. Constant-modulus phase-shift keying (PSK),
including low-order formats such as quadrature PSK (QPSK), suppresses data-induced sidelobes and benefits
sensing, whereas higher-order quadrature amplitude modulation (QAM)
improves spectral efficiency at the cost of
amplitude fluctuations that degrade sensing performance~\cite{du2024reshaping,yang2024constellation,keskin2025tradeoffs}.
Sensing-assisted adaptive modulation further adjusts the modulation order
according to the propagation conditions, balancing throughput and
reliability~\cite{mangal2025adaptive,li2026adaptation}. However, because the selected modulation order
reflects the sensed environment and is observable without decoding, it also
creates a sensing-privacy risk. An unintended receiver can recognize the
modulation order from the received signal alone, and thereby infer when
sensing-related transmissions occur. This allows a passive eavesdropper to
process only those transmissions, which reduces its computational and energy
cost of unauthorized tracking.

\begin{figure}[!t]
\centering
\includegraphics[width=\columnwidth]{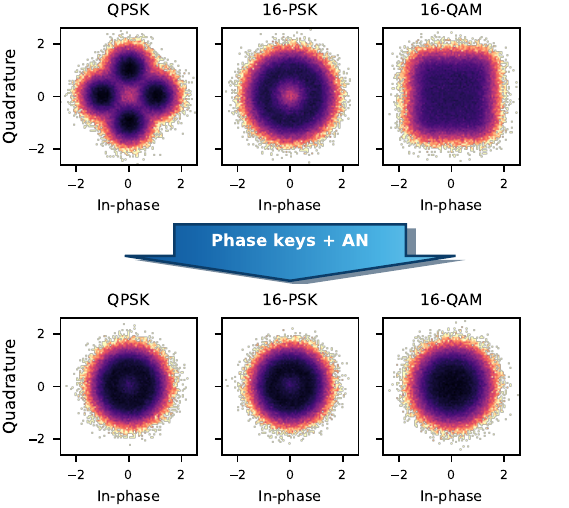}
\caption{Illustration of visible modulation-fingerprint erasure in QPSK,
16-PSK, and 16-QAM constellation clouds.}
\label{fig:illustrative_psk_cloud}
\end{figure}

Artificial noise (AN) is widely used for physical-layer secrecy
\cite{goel2008artificial}, and secure ISAC designs also employ AN to
protect sensing functionality \cite{zou2024securing}.
For communication, Han et al.~\cite{han2026matched} study
Fourier-curve constellations with tangent AN and covariance-aware
decoding. Harmonic redundancy, known phase keys, and symbol-dependent AN
covariance enable covariance-aware demodulation of higher-order
modulation under AN. {\color{black}Phase keys and tangent AN have also been combined as two protection
layers for ISAC waveforms~\cite{fang2026waveform}.}
A separate question remains: do phase keys and AN protect waveform
statistics from revealing the modulation format? Phase and differential-phase histograms provide
established features for modulation recognition \cite{su2003comparison}.

We study this question through the probability density functions
(PDFs) of received phases and adjacent-subcarrier phase differences. Modulation-dependent statistical structure constitutes a modulation
fingerprint, which phase keys and AN can visually conceal, as
illustrated in Fig.~\ref{fig:illustrative_psk_cloud}. The respective roles of phase keys and AN in modulation-fingerprint
concealment remain an open question requiring further characterization.
This characterization also allows a legitimate receiver
that knows the phase keys and waveform configuration to
predict peak heights and aligned locations. We focus on PSK because QAM requires joint amplitude--phase modeling,
which we leave for future work. Section~II presents the system model. Section~III characterizes the
received-phase and phase-difference PDFs. Section~IV presents the
numerical results for modulation-fingerprint concealment and known-key
modulation-order identification. Section~V concludes the paper.

\section{System Model}
\subsection{Harmonic Modulation and Tangent Artificial Noise}
We consider $M$-PSK modulation with phases $\theta_{A_n}=2\pi A_n/M$,
where $A_n$ are independent and uniform on $\{0,\ldots,M-1\}$ and
$M\in\mathcal M=\{2,4,8,16,32,64\}$. Each burst contains $N$ symbols of order $M$; $M=2$ corresponds to
binary PSK (BPSK). Fourier-curve modulation
maps each phase to a unit-energy vector of $k$ harmonic
phasors~\cite{han2026matched,fang2026waveform}:
\begin{equation}
\bm x_M(A_n)=\frac{1}{\sqrt{k}}
 [e^{j\theta_{A_n}},\ldots,e^{jk\theta_{A_n}}]^{\mathsf T}.
\end{equation}
For $n=0,\ldots,N-1$, symbols occupy successive groups of $k$ allocated
subcarriers, giving $Nk$ components per burst.

The phase-key matrix $\bm\Phi=[\phi_m[n]]\in[0,2\pi)^{N\times k}$
indexes symbol positions by row and harmonics by column.
With $\bm D_n=\operatorname{diag}(e^{j\phi_1[n]},\ldots,e^{j\phi_k[n]})$,
the keyed codeword is $\bm x_{M,n}=\bm D_n\bm x_M(A_n)$.
With phase keys fixed, the phase derivative of the Fourier curve,
normalized by $v_k$ with $v_k^2=k^{-1}\sum_{m=1}^k m^2$, gives
the unit tangent direction:
\begin{equation}
[\hat{\bm t}_{M,n}]_m=\frac{jm}{\sqrt{k}v_k}
e^{j(m\theta_{A_n}+\phi_m[n])}.
\end{equation}
Tangent AN perturbs the phase-bearing curve coordinate, creating
symbol-dependent covariance for covariance-aware
demodulation~\cite{han2026matched,fang2026waveform}. Phase keys rotate
both the codeword and its tangent.
With independent real draws $\xi_n\sim\mathcal N(0,1)$ across positions,
each shared by all $k$ harmonics, the transmitted vector is
\begin{equation}
\bm s[n]=\sqrt{1-\beta}\,\bm x_{M,n}
+\sqrt{\beta}\,\xi_n\hat{\bm t}_{M,n},
\quad 0\leq\beta<1.
\end{equation}
Thus $\E\|\bm s[n]\|^2=1$. Receivers observe
\begin{equation}
\bm y[n]=h\bm s[n]+\bm w[n],\qquad
\bm w[n]\sim\mathcal{CN}(\bm0,\sigma_w^2\bm I_k).
\end{equation}
With $h=1$, the per-component signal-to-noise ratio (SNR) is $\gamma=1/(k\sigma_w^2)$,
including AN; the useful-signal contribution is $(1-\beta)\gamma$.

\subsection{Phase Keys}
We define three types of phase keys.
\textit{Shared Lookup-Table Key.} Independent component phases
$\phi_m[n]=\phi_m$ are reused within a block. Keys can be updated by
transmitting a new vector or selecting an entry from a pre-shared
blockwise lookup table, eliminating per-block key-vector transmission
when table selection is synchronized.
\textit{Smooth Position-Dependent Key.} Component phases vary with $n$
through the parameterized construction in~\cite{fang2026waveform}.
\textit{Seed-Expanded Pseudorandom Key.} A shared seed and burst counter
generate position- and component-dependent phases as
in~\cite{fang2026waveform}.

{\color{black}
The key-update choice also depends on the service. In the communication
domain, a transmitter and user equipment may use a blockwise keyed lookup
table, reusing one component-wise key vector over a block to limit key
signaling overhead.
In the sensing domain, two trusted base stations can exchange short
parameter sets for deterministic key generation over their backhaul, making
position-dependent or seed-expanded phase keys more practical. A pre-shared lookup table can also store parameter sets for deterministic
key generation. Their confidentiality relies on the table remaining secret. Key-distribution security and attacks exploiting
additional key knowledge are outside the scope of this paper.
}

\section{Phase Statistics and Modulation Fingerprints}
AN and receiver noise introduce random phase errors, spreading
observations around the transmitted phase locations. The modulation
order $M$ and number of components $k$ determine how
these contributions combine and where the received PDF has high or
low density. A key rotates one component's density; combining differently
rotated components can change both peak locations and heights.

\subsection{Phase-Separation Modeling}
We first model the random phase error caused by thermal receiver
noise, then include tangent AN with power fraction $\beta$. With $h=1$, scaling one component
by $\sqrt{k}$ gives $W=\sqrt{k}w_m\sim\mathcal{CN}(0,1/\gamma)$;
its real and imaginary variances are $1/(2\gamma)$. Without a key or AN,
the received phase on component $m$ is
\begin{equation}
\Psi_m[n]=\operatorname{Arg}(e^{jm\theta A_n}+W),
\end{equation}
where $\theta=2\pi/M$ and $A_n$ is uniform on
$\{0,\ldots,M-1\}$. We characterize the noise-induced phase error
through its $r$th circular moment, the $r$th Fourier coefficient of its
distribution:

\begin{equation}
c_{m,r}(0,\gamma)=\E_W[e^{jr\operatorname{Arg}(1+W)}].
\end{equation}
Here $r=1,2,\ldots$ indexes $r$-fold phase structure, distinct from
harmonic index $m$ and component count $k$. The expectation averages
receiver-noise realizations. Conditioned on
$A_n=a$, circular symmetry implies that $We^{-jm\theta a}$ has the same
distribution as $W$. Hence the conditional phase moment is
$e^{j2\pi rma/M}c_{m,r}(0,\gamma)$. Averaging over the $M$ equally likely
symbol indices yields
\begin{equation}
\begin{aligned}
\E[e^{jr\Psi_m[n]}]
&=c_{m,r}(0,\gamma)\frac{1}{M}\sum_{a=0}^{M-1}e^{j2\pi rma/M}\\
&=\mathbf 1_{\{M\mid rm\}}c_{m,r}(0,\gamma).
\end{aligned}
\end{equation}
The average of the $M$th roots of unity equals one if $M$ divides $rm$
and zero otherwise. Thus PSK selects nonzero circular moments, while noise attenuates them.

Including tangent AN with fraction $\beta$ gives the phase-error variable
and its Fourier coefficient:
\begin{equation}
Z_m=\sqrt{1-\beta}+j\sqrt{\beta}\,m\xi/v_k+W.
\label{eq:phase_error_variable}
\end{equation}
\begin{equation}
c_{m,r}(\beta,\gamma)=\E_{\xi,W}[e^{jr\operatorname{Arg}Z_m}].
\label{eq:phase_error_coefficient}
\end{equation}
Let $p_m(\psi)$ denote the density of phase error
$\psi=\operatorname{Arg}Z_m$ on component $m$. We evaluate this density
and its Fourier coefficients deterministically to characterize AN and
receiver-noise effects.

\textbf{Deterministic quadrature form:} The real and imaginary
parts of $Z_m$ form a two-dimensional Gaussian with mean $(a,0)$
and independent variances $\sigma_x^2$ and $\sigma_{y,m}^2$, where
$a=\sqrt{1-\beta}$, $\sigma_x^2=1/(2\gamma)$, and
$\sigma_{y,m}^2=1/(2\gamma)+\beta m^2/v_k^2$.
Integrating their joint density along
$(\rho\cos\psi,\rho\sin\psi)$, $\rho\geq0$, gives the
projected-normal phase density $p_m(\psi)$ \cite{wang2013projected};
the factor $\rho$ is the polar-coordinate Jacobian.
Define
$A_m(\psi)=\cos^2\psi/\sigma_x^2+\sin^2\psi/\sigma_{y,m}^2$ and
$B_m(\psi)=a\cos\psi/\sigma_x^2$. The radial integral is
\begin{equation*}
\begin{aligned}
p_m(\psi)=\int_0^\infty &\frac{\rho}{2\pi\sigma_x\sigma_{y,m}}
\exp\!\left[-\frac{(\rho\cos\psi-a)^2}{2\sigma_x^2}\right]\\
&\times\exp\!\left[-\frac{\rho^2\sin^2\psi}
{2\sigma_{y,m}^2}\right]d\rho.
\end{aligned}
\end{equation*}
The Fourier coefficient is the circular moment~\cite{mardia2000directional}.
Symmetry eliminates its sine term; evaluating the radial integral gives
\begin{equation}
\left\{
\begin{aligned}
c_{m,r}&=\int_0^{2\pi}\cos(r\psi)p_m(\psi)\,d\psi,\\
p_m(\psi)&=\frac{e^{-a^2/(2\sigma_x^2)}}
{2\pi\sigma_x\sigma_{y,m}A_m(\psi)}H_m(\psi),\\
H_m(\psi)&=1+B_m(\psi)\sqrt{\frac{2\pi}{A_m(\psi)}}
e^{B_m(\psi)^2/[2A_m(\psi)]}\\
&\hspace{1em}\times
\Phi\!\left(\frac{B_m(\psi)}{\sqrt{A_m(\psi)}}\right),
\end{aligned}
\right.
\label{eq:deterministic_phase_coefficient}
\end{equation}
where $\Phi$ is the standard normal cumulative distribution function.
Thus $c_{m,r}$ depends on the AN fraction $\beta$ and on the
receiver-noise distribution through $\gamma$; the expectation averages
over independent $\xi\sim\mathcal N(0,1)$ and
$W\sim\mathcal{CN}(0,1/\gamma)$.
Receiver noise contributes equally to the real- and imaginary-part
variances of $Z_m$; as it dominates, the phase PDF becomes uniform
and its peaks disappear. Although $\xi$ is random, it is real, so
tangent AN produces a random displacement only along the tangent
direction. Increasing $\beta$ reduces $a$ and increases $\sigma_{y,m}^2$,
while $\sigma_x^2$ remains unchanged. This elongates the
Gaussian cloud rather than spreading it circularly. This can weaken existing phase peaks while
creating other concentrations; hence the maximum phase-PDF height
need not decrease monotonically with $\beta$. The coefficients $c_{m,r}(\beta,\gamma)$ describe this phase-density redistribution.

\subsection{Phase-Peak Measures}
Conditioned on the realized phase-key matrix $\bm\Phi$, the phase density
pooled over all $Nk$ components is
\begin{equation*}
f_{\rm pool}(\psi)=\frac{1}{2\pi}\left[1+2\operatorname{Re}
\sum_{r=1}^{\infty}C_r e^{-jr\psi}\right].
\end{equation*}
with Fourier coefficients
\begin{equation*}
C_r=\frac{1}{k}\sum_{m=1}^{k}\mathbf1_{\{M\mid rm\}}
c_{m,r}(\beta,\gamma)\,\overline g_{m,r},
\end{equation*}
and position-averaged key rotations
\begin{equation*}
\overline g_{m,r}=\frac1N\sum_{n=0}^{N-1}e^{jr\phi_m[n]}.
\end{equation*}
The peak is
\begin{equation*}
P_{\rm pool}(M,\bm\Phi,\beta,\gamma,k)=\max_{\psi}f_{\rm pool}(\psi).
\end{equation*}
A reused key has identical rows, $\phi_m[n]=\phi_m$, reducing the
phase-key average to a $k$-component average. Position-dependent keys
can vary in both indices. Prediction uses the realized phase-key matrix, while
symbols, AN, and receiver noise are averaged; maximizing the density
numerically gives $P_{\rm pool}$.
The coefficient $C_r$ measures the combined $r$-fold phase structure
in the pooled received PDF. In its sum, $\mathbf1_{\{M\mid rm\}}$
selects the harmonics that contribute at order $r$,
$c_{m,r}(\beta,\gamma)$ describes their AN-and-noise phase error,
and $e^{jr\phi_m[n]}$ applies their key rotations. 
Averaging over independently refreshed keys replaces each realized
rotation by $g_r=\E_\phi[e^{jr\phi}]$, giving
\begin{equation}
C_r^{\star}=\frac{g_r}{k}\sum_{m=1}^{k}
\mathbf 1_{\{M\mid rm\}}c_{m,r}(\beta,\gamma).
\label{eq:refreshed_pooled_coefficient}
\end{equation}
If the phase key on each harmonic $m$ is independently refreshed at
every symbol position from $\mathcal U[0,2\pi)$, then $g_r=0$ and
thus $C_r^{\star}=0$ at every nonzero order. The pooled density is
flat, with $P_{\rm pool}=1/(2\pi)$.

For reused $b$-bit keys in Figs.~2--3, quantization restricts each phase to $\phi_m=2\pi\ell_m/Q$, where $Q=2^b$.
Changing the grid can change $\phi_m$ and hence the factor
$e^{jr\phi_m}$, shifting the received-phase density of harmonic $m$.
The pooled phase-density expression above averages the five harmonic
densities, so the pooled peak position and height can change.
Reducing $b$ does not imply a monotonic change in $P_{\rm pool}$.

For the phase-key matrix $\bm\Phi$, define
$\Delta=\operatorname{Arg}(y_{\rm next}y_{\rm current}^{*})$ as the
phase difference between received phasors on successive allocated
subcarriers. Its density and peak are
\begin{equation}
\begin{aligned}
f_{\rm pool}^{\Delta}(\delta)&=\frac{1}{2\pi}\left[1+2\operatorname{Re}
\sum_{r=1}^{\infty}D_r e^{-jr\delta}\right],\\
P_{\rm pool}^{\Delta}(M,\bm\Phi,\beta,\gamma,k,N)
&=\max_{\delta}f_{\rm pool}^{\Delta}(\delta).
\end{aligned}
\label{eq:pooled_difference_peak}
\end{equation}
Within a symbol, the nominal phase difference between neighboring
harmonics is $\theta_{A_n}$; averaging the symbol gives
$\mathbf1_{\{M\mid r\}}$. Including the position-dependent keys yields
\begin{equation}
D_r=\frac{\displaystyle\sum_{n=0}^{N-1}\sum_{m=1}^{k-1}A_{m,r}[n]
+\displaystyle\sum_{n=0}^{N-2}B_r[n]}{Nk-1}.
\label{eq:pooled_difference_coefficient}
\end{equation}
The within-symbol and boundary contributions are
\begin{equation*}
\begin{aligned}
A_{m,r}[n]&=\mathbf1_{\{M\mid r\}}
 e^{jr(\phi_{m+1}[n]-\phi_m[n])}d_{m,r},\\[2pt]
B_r[n]&=\mathbf1_{\{M\mid r\}}
 e^{jr(\phi_1[n+1]-\phi_k[n])}c_{1,r}c_{k,r}^{*}.
\end{aligned}
\end{equation*}
The adjacent-difference peak also depends on $N$ through the pair
counts in $D_r$.
Here $D_r$ is the $r$th Fourier coefficient of the pooled
adjacent-subcarrier phase-difference density. Each $A_{m,r}[n]$ is the
coefficient for a pair of neighboring harmonics within one symbol;
$B_r[n]$ is the coefficient for the boundary pair from harmonic $k$ to
harmonic 1 of the next symbol. Their exponential factors encode the
realized phase-key differences between the paired components. The factor
$d_{m,r}=\E[e^{jr(\operatorname{Arg}Z_{m+1}-
\operatorname{Arg}Z_m)}]$ uses the same AN draw $\xi$ for both
harmonics, whereas $c_{1,r}c_{k,r}^{*}$ uses independent draws across
the boundary. \textbf{Key reuse can preserve structure in the phase-difference PDF.}
For $\phi_m[n]=\phi_m$, the key differences are constant, giving
$D_r=[N\sum_m A_{m,r}+(N-1)B_r]/(Nk-1)$ without cancellation
across positions. Neighboring harmonics also share $\xi$, allowing
partial cancellation of their AN-induced rotations. These dominant
pairs can therefore retain modulation fingerprints, including
QPSK's fourfold structure.

\begin{algorithm}[t]
\scriptsize
\caption{Peak/grid modulation-order inference}
\label{alg:grid_peaks}
\begin{algorithmic}[1]
\STATE Input one burst; choose phase or adjacent difference and $\mathcal L=\{4,8,16,32,64\}$.
\STATE \label{line:grid_hist}Smooth the 1024-bin histogram: $\widetilde h=G_2*h$ (two-bin Gaussian width).
\STATE \label{line:grid_peaks}Find circular local maxima separated by at least four bins. Retain $\mathcal P=\{(\omega_i,a_i):a_i>\eta\}$, where $a_i$ is peak prominence and
\[
\eta=\operatorname{quantile}_{0.99}\!\left\{\max_i a_i^{(b)}\right\}_{b=1}^{2000}
\]
uses independent uniform-phase calibration histograms. If $\mathcal P=\varnothing$, return unresolved.
\FOR{each $L\in\mathcal L$}
\STATE \label{line:grid_grid}Set $s_L=2\pi/L$; test rotations $\alpha=t s_L/128$, $t=0,\ldots,127$, with centers $c_j=\alpha+j s_L$.
\STATE \label{line:grid_match}Assign each peak to its nearest circular center. Let $d_i$ be that distance and retain matches with $d_i\leq0.2s_L$.
\STATE For each center, retain its largest reward $w_j=\max_i a_i(1-d_i/(0.2s_L))$ among assigned matches; set $w_j=0$ if unmatched. Let $K$ be their count.
\STATE \label{line:grid_score}Retain the best rotation score:
\[
Q_L=\max_\alpha\left[\frac{\sum_j w_j}{\sum_i a_i}-\frac{L-K}{L}\right].
\]
\ENDFOR
\STATE \label{line:grid_threshold}Set $L^\star=\arg\max_L Q_L$ and $Q_{(2)}=\max_{L\ne L^\star}Q_L$. Calibrate
\[
\tau=\max\!\left(0,\operatorname{quantile}_{0.99}
\{\max_L Q_L^{(b)}\}_{b=1}^{1000}\right)
\]
from separate uniform-phase histograms.
\STATE \label{line:grid_decision}Return $L^\star$ if $Q_{L^\star}>\tau$ and $Q_{L^\star}-Q_{(2)}\geq0.10$; otherwise return unresolved.
\end{algorithmic}
\end{algorithm}
\section{Numerical Results}
\subsection{Phase Distributions and Peak Validation}
\begin{figure}[!t]
\centering
\includegraphics[width=0.82\columnwidth]{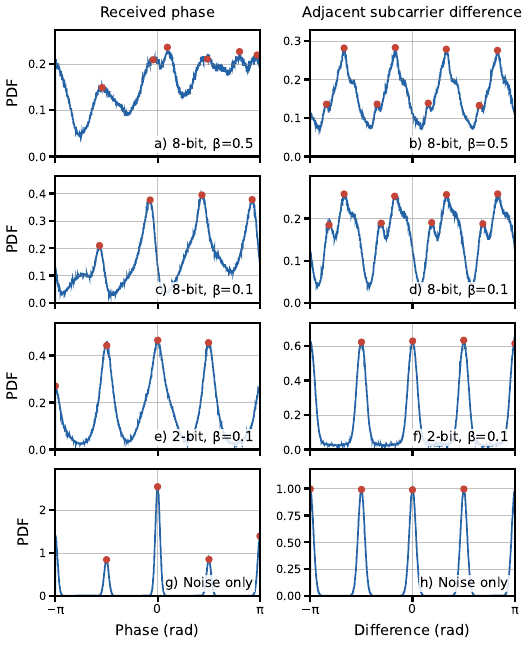}
\caption{QPSK received-phase (left) and adjacent-subcarrier phase-difference (right) PDFs. Red dots mark significant peaks used by Algorithm~\ref{alg:grid_peaks}.}
\label{fig:shared_key_beta_quantization}

\vspace{3pt}
\begingroup
\centering
\setcounter{table}{0}
\captionof{table}{Peak PDF ($\mathrm{rad}^{-1}$) and inferred order for Fig.~2. Model phase and difference values use the pooled phase-density expression and \eqref{eq:pooled_difference_peak}--\eqref{eq:pooled_difference_coefficient}. Order inference uses Algorithm~\ref{alg:grid_peaks}.}
\label{tab:shared_key_peaks}
\scriptsize
\setlength{\tabcolsep}{0pt}
\renewcommand{\arraystretch}{1.05}
\begin{tabular}{@{}C{0.10\columnwidth}C{0.07\columnwidth}
C{0.18\columnwidth}C{0.13\columnwidth}C{0.12\columnwidth}
C{0.395\columnwidth}@{}}
\toprule[1.2pt]
\rowcolor{gray!20}
\textbf{Key} & \textbf{$\beta$} & \textbf{Statistic} &
\textbf{Predicted peak} & \textbf{Simulated peak} & \textbf{Inferred order}\\
\hline
\rowcolor{gray!8}
8-bit & 0.5 & Phase &
0.226 & 0.226 &
4\\
\rowcolor{gray!15}
 & & Difference & 0.273 & 0.276 & 4\\
\rowcolor{gray!8}
8-bit & 0.1 & Phase & 0.394 & 0.395 & 4\\
\rowcolor{gray!15}
 & & Difference & 0.253 & 0.253 & 4\\
\rowcolor{gray!8}
2-bit & 0.1 & Phase & 0.454 & 0.455 & 4\\
\rowcolor{gray!15}
 & & Difference & 0.612 & 0.615 & 4\\
\rowcolor{gray!8}
None & 0 & Phase & 2.348 & 2.353 & 4\\
\rowcolor{gray!15}
 & & Difference & 0.958 & 0.961 & 4\\
\bottomrule[1.2pt]
\end{tabular}
\endgroup
\end{figure}

\begin{figure}[!t]
\centering
\includegraphics[width=0.80\columnwidth]{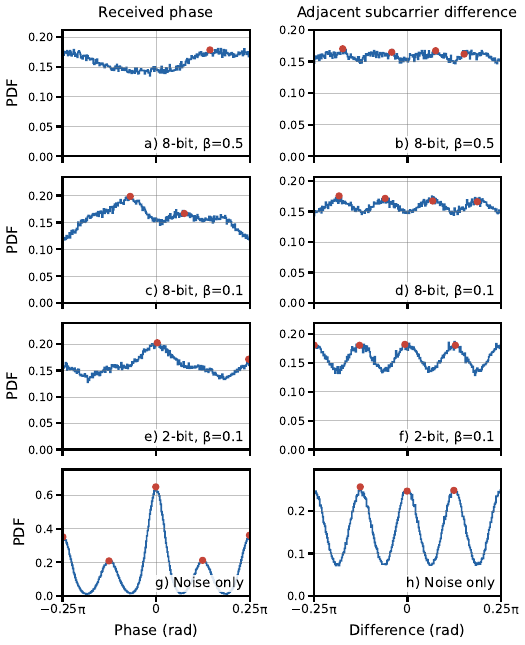}
\caption{16-PSK received-phase (left) and adjacent-subcarrier phase-difference (right) PDFs, shown over $[-0.25\pi,0.25\pi]$. Red dots mark significant peaks used by Algorithm~\ref{alg:grid_peaks}, which operates on the full circle.}
\label{fig:diagnostic_phase_cloud}

\vspace{3pt}
\begingroup
\centering
\setcounter{table}{1}
\captionof{table}{Maximum PDF ($\mathrm{rad}^{-1}$) in the Fig.~3 window and full-circle inferred order from Algorithm~\ref{alg:grid_peaks}. The true order is 16.}
\label{tab:shared_key_16psk_peaks}
\scriptsize
\setlength{\tabcolsep}{0pt}
\renewcommand{\arraystretch}{1.05}
\begin{tabular}{@{}C{0.10\columnwidth}C{0.07\columnwidth}
C{0.18\columnwidth}C{0.13\columnwidth}C{0.12\columnwidth}
C{0.395\columnwidth}@{}}
\toprule[1.2pt]
\rowcolor{gray!20}
\textbf{Key} & \textbf{$\beta$} & \textbf{Statistic} &
\textbf{Predicted peak} & \textbf{Simulated peak} & \textbf{Inferred order}\\
\hline
\rowcolor{gray!8}
8-bit & 0.5 & Phase & 0.182 & 0.181 & 4\\
\rowcolor{gray!15}
 & & Difference & 0.164 & 0.170 & 8\\
\rowcolor{gray!8}
8-bit & 0.1 & Phase & 0.196 & 0.198 & 4\\
\rowcolor{gray!15}
 & & Difference & 0.169 & 0.175 & 16\\
\rowcolor{gray!8}
2-bit & 0.1 & Phase & 0.196 & 0.204 & 8\\
\rowcolor{gray!15}
 & & Difference & 0.180 & 0.187 & 16\\
\rowcolor{gray!8}
None & 0 & Phase & 0.634 & 0.650 & 16\\
\rowcolor{gray!15}
 & & Difference & 0.249 & 0.257 & 16\\
\bottomrule[1.2pt]
\end{tabular}
\vspace{4pt}
\setcounter{table}{2}
\captionof{table}{Blind peak/grid matching outcomes (\%). Each cell is Correct / Wrong / Unresolved. Baseline: no key or AN.}
\label{tab:smooth_peak_failure}
\scriptsize
\setlength{\tabcolsep}{0pt}
\renewcommand{\arraystretch}{1.05}
\begin{tabular}{@{}C{0.12\columnwidth}C{0.18\columnwidth}*{4}{C{0.175\columnwidth}}@{}}
\toprule[1.2pt]
\rowcolor{gray!20}
\textbf{Order} & \textbf{Statistic} & \textbf{Baseline} & \textbf{Shared} & \textbf{Smooth} & {\fontsize{5}{6}\selectfont\textbf{Seed-expanded}}\\
\hline
\rowcolor{gray!8}
QPSK & Phase & 100 / 0 / 0 & 79 / 0 / 21 & 4 / 0 / 96 & 0 / 0 / 100\\
\rowcolor{gray!15}
 & Difference & 100 / 0 / 0 & 90 / 2 / 8 & 0 / 0 / 100 & 1 / 0 / 99\\
\rowcolor{gray!8}
8-PSK & Phase & 100 / 0 / 0 & 1 / 72 / 27 & 0 / 1 / 99 & 0 / 1 / 99\\
\rowcolor{gray!15}
 & Difference & 100 / 0 / 0 & 72 / 10 / 18 & 0 / 1 / 99 & 0 / 2 / 98\\
\rowcolor{gray!8}
16-PSK & Phase & 100 / 0 / 0 & 0 / 48 / 52 & 0 / 1 / 99 & 0 / 1 / 99\\
\rowcolor{gray!15}
 & Difference & 100 / 0 / 0 & 0 / 14 / 86 & 0 / 1 / 99 & 0 / 2 / 98\\
\rowcolor{gray!8}
32-PSK & Phase & 0 / 88 / 12 & 0 / 1 / 99 & 0 / 1 / 99 & 0 / 0 / 100\\
\rowcolor{gray!15}
 & Difference & 0 / 6 / 94 & 0 / 1 / 99 & 0 / 0 / 100 & 0 / 1 / 99\\
\rowcolor{gray!8}
64-PSK & Phase & 0 / 33 / 67 & 0 / 1 / 99 & 0 / 2 / 98 & 0 / 1 / 99\\
\rowcolor{gray!15}
 & Difference & 0 / 4 / 96 & 0 / 0 / 100 & 0 / 0 / 100 & 0 / 1 / 99\\
\bottomrule[1.2pt]
\end{tabular}

\endgroup
\end{figure}

We first examine how the AN fraction $\beta$, phase keys, and
modulation order affect the received-phase and phase-difference PDFs
in Figs.~\ref{fig:shared_key_beta_quantization} and
\ref{fig:diagnostic_phase_cloud}. Tables~\ref{tab:shared_key_peaks} and
\ref{tab:shared_key_16psk_peaks} validate the predicted peak values
against simulation and report modulation orders inferred by
Algorithm~\ref{alg:grid_peaks}.\footnote{Histogram-based PSK recognition follows \cite{su2003comparison}. Algorithm~\ref{alg:grid_peaks} smooths counts (line~\ref{line:grid_hist}), selects peaks (line~\ref{line:grid_peaks}), matches grids (lines~\ref{line:grid_grid}--\ref{line:grid_match}), and scores and thresholds candidates (lines~\ref{line:grid_score}--\ref{line:grid_decision}). Here $b$ indexes calibration histograms and $a_i^{(b)}$ is peak prominence. Calibration uses 25,000 samples; 1000 additional uniform histograms provide null evaluation. Settings are fixed before testing.} Each PDF pools 100 bursts of
$N=5000$ symbols at $k=5$ and 20 dB, with one key vector fixed
across bursts. Both modulations use four cases: 8-bit/$\beta=0.5$,
8-bit/$\beta=0.1$, 2-bit/$\beta=0.1$, and no key/no AN. Quantized
phases lie on uniform grids over $[0,2\pi)$. Display and blind
inference use 1024 bins over $[-\pi,\pi)$. Predicted peaks use the
deterministic-quadrature form of $c_{m,r}$ in
\eqref{eq:deterministic_phase_coefficient}, substituted into the pooled
PDF models; the shared-AN pair coefficient is likewise evaluated by
Gaussian quadrature. Simulation peaks are maxima of the received-data
histograms, using the same bins as their predictions.

Fig.~\ref{fig:shared_key_beta_quantization} compares QPSK phase
and difference PDFs with one fixed key reused over 100 bursts.
Red markers indicate significant local maxima. Relative to the
noise-only phase PDF, the quantized phase keys shift peak locations
and reshape pooled peak heights. The finer 8-bit grid permits rotations
beyond the QPSK-aligned rotations of the 2-bit grid. Increasing
$\beta$ from 0.1 to 0.5 introduces additional phase concentrations,
giving six significant peaks in the received-phase PDF. In the
difference PDF, additional peaks also appear, but the fourfold
structure remains clearly visible and is not erased by the reused
phase keys in this setup. In Table~\ref{tab:shared_key_peaks}, predicted and simulated peak
values agree closely, with several identical to the reported precision.
Algorithm~\ref{alg:grid_peaks} also identifies QPSK in every panel
by matching the dominant structure rather than equating peak count
with modulation order. {\color{black}These pooled decisions differ from the
individual-burst rates in Table~\ref{tab:smooth_peak_failure}.}

Fig.~\ref{fig:diagnostic_phase_cloud} shows the corresponding
16-PSK phase and difference PDFs. Relative to the noise-only case,
phase keys and AN shift and reshape the pooled phase peaks. For both
$\beta=0.1$ and $\beta=0.5$, the detected local peaks in the keyed
received-phase PDFs do not support correct 16-PSK identification.
The difference PDF retains clearer regularly spaced peaks at
$\beta=0.1$, whereas the 8-bit/$\beta=0.5$ case is less distinct.
Only $[-0.25\pi,0.25\pi]$ is displayed; detection uses the full circle.
Compared with QPSK, phase keys and AN make peak detection more
challenging for 16-PSK. Four local peaks can remain visible within
the displayed window, but their smaller separation and irregular spacing between detected
peaks make the underlying order harder to identify; {\color{black}four peaks in this
window do not imply a globally fourfold PDF.}
In Table~\ref{tab:shared_key_16psk_peaks}, the discrepancies between
predicted and simulated peak values are larger than for QPSK in
Table~\ref{tab:shared_key_peaks}, particularly for the difference
PDFs. {\color{black}Thus the near-identical peak agreement observed for QPSK does
not extend to all 16-PSK cases.}

Table~\ref{tab:smooth_peak_failure} evaluates both statistics under
three key rules, using 100 different key realizations per modulation
order and rule, one per burst, at 20 dB, $\beta=0.5$, $N=5000$,
and $k=5$, alongside a no-key/no-AN baseline. \textit{Correct} means the inferred order equals the
transmitted order; \textit{wrong} means a different order is returned;
\textit{unresolved} means no candidate passes the acceptance tests.
With shared keys, differences raise correct identification from
79\% to 90\% for QPSK and from 1\% to 72\% for 8-PSK, exposing
structure obscured in the phase PDFs. Higher-order PSK with reused phase keys yields
no correct decisions. Smooth and seed-expanded keys produce
96--100\% \textit{unresolved} outcomes, indicating suppression of
this detector's exploitable peak patterns. The baseline identifies QPSK through 16-PSK in all tested bursts,
but also fails at 32-PSK and 64-PSK, {\color{black}exposing a detector limitation
even without protection. Higher-order detection may improve at higher SNR.}

{\color{black}

}
\setcounter{table}{3}
\begin{table*}[!t]
\centering
\caption{Known-key modulation-order identification (\%) from pooled received-phase density: (a) component-count sweep, (b) AN-fraction sweep, and (c) SNR sweep.}
\label{tab:known_key_order_accuracy}
\scriptsize
\setlength{\tabcolsep}{0pt}
\renewcommand{\arraystretch}{1.12}
\begin{tabular}{@{}C{0.085\textwidth}*{4}{C{0.0617\textwidth}}!{\vrule width 1.2pt}C{0.085\textwidth}*{4}{C{0.0617\textwidth}}!{\vrule width 1.2pt}C{0.085\textwidth}*{4}{C{0.0617\textwidth}}@{}}
\toprule[1.2pt]
\rowcolor{gray!20}
\multicolumn{5}{c!{\vrule width 1.2pt}}{\textbf{(a) Measured: 20 dB, $\beta=0.5$}} &
\multicolumn{5}{c!{\vrule width 1.2pt}}{\textbf{(b) Four-seed mean: $k=5$, 20 dB}} &
\multicolumn{5}{c}{\textbf{(c) SNR sweep: $k=5$, $\beta=0.5$}}\\
\rowcolor{gray!20}
\textbf{Order} & \textbf{$k=1$} & \textbf{$k=3$} & \textbf{$k=5$} & \textbf{$k=7$} &
\textbf{Order} & \textbf{$\beta=0.1$} & \textbf{$0.3$} & \textbf{$0.5$} & \textbf{$0.7$} &
\textbf{Order} & \textbf{0 dB} & \textbf{5 dB} & \textbf{20 dB} & \textbf{40 dB}\\
\hline
\rowcolor{gray!8}
BPSK & 100.0 & 100.0 & 100.0 & 100.0 & BPSK & 100.0 & 100.0 & 100.0 & 100.0 & BPSK & 100.0 & 100.0 & 100.0 & 100.0\\
\rowcolor{gray!15}
QPSK & 100.0 & 100.0 & 100.0 & 100.0 & QPSK & 100.0 & 100.0 & 100.0 & 100.0 & QPSK & 100.0 & 100.0 & 100.0 & 100.0\\
\rowcolor{gray!8}
8-PSK & 96.5 & 100.0 & 99.0 & 100.0 & 8-PSK & 100.0 & 100.0 & 98.4 & 100.0 & 8-PSK & 50.2 & 82.8 & 97.8 & 98.1\\
\rowcolor{gray!15}
16-PSK & 51.5 & 81.0 & 99.0 & 93.5 & 16-PSK & 100.0 & 91.8 & 98.6 & 98.9 & 16-PSK & 29.7 & 69.8 & 98.4 & 98.9\\
\rowcolor{gray!8}
32-PSK & 31.0 & 52.5 & 56.0 & 65.5 & 32-PSK & 65.5 & 67.8 & 57.2 & 94.2 & 32-PSK & 28.6 & 50.9 & 56.2 & 55.4\\
\rowcolor{gray!15}
64-PSK & 33.5 & 35.5 & 60.0 & 60.5 & 64-PSK & 62.4 & 68.6 & 55.8 & 95.0 & 64-PSK & 29.5 & 51.8 & 54.4 & 53.7\\
\hline
\rowcolor{gray!20}
Bal. acc. & 68.8 & 78.2 & 85.7 & 86.6 & Bal. acc. & 88.0 & 88.0 & 85.0 & 98.0 & Bal. acc. & 56.3 & 75.9 & 84.5 & 84.4\\
\bottomrule[1.2pt]
\end{tabular}
\end{table*}
\subsection{Known-Key Modulation-Order Identification}

Consider a legitimate receiver that knows the realized phase keys
and waveform configuration, but receives no explicit signaling of the
modulation order. It can estimate the order after removing the phase
keys and estimating and cancelling AN. An additional option is to
compare the received-phase PDF directly with the key-conditioned
quadrature prediction for each candidate order, before phase-key removal
and symbol demodulation.
For phase bin $j$, let $h_j$ and $f_{M,j}$ be the measured and predicted
PDF heights, with bin width $\Delta\psi$. We select the order minimizing
\begin{equation}
 -\sum_j h_j\Delta\psi\log(f_{M,j}\Delta\psi).
 \label{eq:known_key_full_density_score}
\end{equation}
This cross-entropy score compares all phase bins before demodulation.

Table~\ref{tab:known_key_order_accuracy} fixes $Nk=5040$ and
$M\in\{2,4,8,16,32,64\}$. Part (a) varies $k$ using 200 bursts
per class at 20 dB and $\beta=0.5$. Part (b) varies $\beta$ using
four seeds of 200 bursts per class at $k=5$ and 20 dB. Part (c)
varies SNR using 2800 bursts per class across eight seeds at $k=5$
and $\beta=0.5$.

In Table~\ref{tab:known_key_order_accuracy}(a), increasing $k$
raises overall identification accuracy under the fixed $Nk$ budget.
The selection rule in the pooled phase-density expression explains why:
on harmonic four, 32-PSK has only eight distinct phase locations,
whereas 64-PSK has sixteen. These locations are farther apart than
the original 32 or 64 phases, so their structure can be easier to
distinguish under noise. Adding harmonics can therefore reveal
modulation structure obscured on the first component, although the
pooled result also depends on the phase keys and AN.
Higher-order PSK remains challenging at 20 dB: the 32-PSK and
64-PSK PDFs have similar peak heights and weak distinguishing
structure, so most remaining misclassifications occur between these
two orders. Part (b) examines how AN changes this distinction.
{\color{black}
Here $c_{4,8}=\mathbb E[\cos(8\operatorname{Arg}Z_4)]$ measures eighth-order phase-error structure on harmonic four, whereas $C_8^{(M)}$ is the pooled received-phase coefficient; at $k=5$,
\begin{equation}
C_8^{(32)}=\frac15c_{4,8}(\beta,\gamma)e^{j8\phi_4},
\qquad C_8^{(64)}=0.
\end{equation}
At 20 dB, deterministic integration gives
\[
\begin{array}{c|rrrr}
\beta & 0.1 & 0.3 & 0.5 & 0.7\\\hline
c_{4,8} & -0.0353 & 0.0574 & -0.0137 & -0.1621
\end{array}
\]
 Its magnitude is smallest
at $\beta=0.5$ among these settings because positive and negative
parts of $\cos(8\epsilon_4)$ nearly cancel in its expectation.
For the fixed key, the predicted maximum peak heights for 32-PSK
and 64-PSK are respectively 0.1609 and 0.1600~$\mathrm{rad}^{-1}$
at $\beta=0.5$, and 0.1709 and 0.1608~$\mathrm{rad}^{-1}$ at
$\beta=0.7$. Thus the peak-height gap increases, making the two modulation
orders easier to distinguish. The classifier uses both peak heights
and locations through comparison of the entire PDF.
This distinction also depends on $k$: although $C_8^{(64)}=0$
at $k=5$, harmonic $m=8$ can contribute when $k\geq8$ because
$64\mid8m$.
}
Increasing the AN fraction therefore does not necessarily change
identification accuracy monotonically. Part (c) shows improved
identification from low to moderate SNR, followed by little change
at high SNR. Thus increasing SNR alone does not ensure perfect identification;
accuracy remains limited by the waveform configuration.

\section{Conclusion and Outlook}
We characterized modulation fingerprints of PSK in a harmonic waveform with
tangent AN through the Fourier moments of the received-phase and
adjacent-subcarrier phase-difference densities. The modulation order
determines which moments are nonzero, while receiver noise and AN attenuate
them and redistribute the density. Deterministic quadrature predicted the
resulting peak heights and locations, and a peak-and-grid detector showed
that the remaining fingerprint is more visible in phase differences than in
received phases.

Future work will extend the analysis to QAM through joint amplitude--phase
modeling, evaluate a broader set of detection statistics, such as
higher-order cumulants and learned classifiers, and consider eavesdroppers
with more knowledge of the waveform.
\bibliographystyle{IEEEtran}
\bibliography{references}

@misc{fang2026waveform,
  author={Zexin Fang and Bin Han and Shuangyang Li and Hans D. Schotten},
  title={Waveform Randomization for Secure {ISAC}},
  year={2026},
  eprint={2610.07994},
  archivePrefix={arXiv},
  note={Submitted to IEEE ICC 2027}
}

@inproceedings{su2003comparison,
 author={Wei Su and John Kosinski},
 title={Comparison and Simulation of Digital Modulation Recognition Algorithms},
 booktitle={Proc. International Symposium on Advanced Radio Technologies (ISART)},
 pages={81--88}, year={2003}
}

@article{wang2013projected,
 author={Fangpo Wang and Alan E. Gelfand},
 title={Directional data analysis under the general projected normal distribution},
 journal={Statistical Methodology}, volume={10}, number={1}, pages={113--127}, year={2013}
}

@book{mardia2000directional,
 author={Kanti V. Mardia and Peter E. Jupp},
 title={Directional Statistics},
 publisher={Wiley}, year={2000}, doi={10.1002/9780470316979}
}

@article{liu2020isac,
  author  = {Liu, F. and Masouros, C. and Petropulu, A. P. and Griffiths, H. and Hanzo, L.},
  title   = {Joint Radar and Communication Design: Applications, State-of-the-Art, and the Road Ahead},
  journal = {IEEE Trans. Commun.},
  year    = {2020},
  volume  = {68},
  number  = {6},
  pages   = {3834--3862}
}

@article{goel2008artificial,
  author  = {Goel, S. and Negi, R.},
  title   = {Guaranteeing Secrecy Using Artificial Noise},
  journal = {IEEE Trans. Wireless Commun.},
  year    = {2008},
  volume  = {7},
  number  = {6},
  pages   = {2180--2189}
}

@article{zou2024securing,
  author  = {Zou, J. and Masouros, C. and Liu, F. and Sun, S.},
  title   = {Securing the Sensing Functionality in ISAC Networks: An Artificial Noise Design},
  journal = {IEEE Trans. Veh. Technol.},
  year    = {2024},
  volume  = {73},
  number  = {11},
  pages   = {17800--17805},
  doi     = {10.1109/TVT.2024.3422036}
}

@article{du2024reshaping,
 author={Zhen Du and Fan Liu and Yifeng Xiong and Tony Xiao Han and Yonina C. Eldar and Shi Jin},
 title={Reshaping the {ISAC} Tradeoff Under {OFDM} Signaling: A Probabilistic Constellation Shaping Approach},
 journal={IEEE Trans. Signal Process.}, volume={72}, pages={4782--4797}, year={2024},
 doi={10.1109/TSP.2024.3465499}
}

@article{yang2024constellation,
 author={Xiaobo Yang and Ruonan Zhang and Daosen Zhai and Fan Liu and Rui Du and Tony Xiao Han},
 title={Constellation Design for Integrated Sensing and Communication With Random Waveforms},
 journal={IEEE Trans. Wireless Commun.}, volume={23}, number={11}, pages={17415--17428}, year={2024},
 doi={10.1109/TWC.2024.3453407}
}

@article{keskin2025tradeoffs,
 author={Musa Furkan Keskin and Mohammad Mahdi Mojahedian and Jesus O. Lacruz and Carina Marcus and Olof Eriksson and Andrea Giorgetti and Joerg Widmer and Henk Wymeersch},
 title={Fundamental Trade-Offs in Monostatic {ISAC}: A Holistic Investigation Toward {6G}},
 journal={IEEE Trans. Wireless Commun.}, volume={24}, number={9}, pages={7856--7873}, year={2025},
 doi={10.1109/TWC.2025.3563197}
}

@inproceedings{mangal2025adaptive,
 author={Jai Mangal and Sumit Darak and Shobha Sundar Ram},
 title={Radar Enabled Adaptive Modulation for Millimeter Wave Integrated Sensing and Communication},
 booktitle={Proc. URSI Asia-Pacific Radio Science Meeting (AP-RASC)}, year={2025},
 doi={10.46620/URSIAPRASC25/GJEW5762}
}

@inproceedings{li2026adaptation,
 author={Ningrui Li and Benxiang Li and Kang Yan and Yusha Liu and Kun Yang},
 title={Link Adaptation for {ISAC} Systems over Imperfect Vehicle-to-Infrastructure Channels},
 booktitle={Proc. IEEE Wireless Communications and Networking Conf. Workshops (WCNCW)},
 pages={1--6}, year={2026}, doi={10.1109/WCNCW67598.2026.11555093}
}

@article{han2026matched,
  author  = {Han, B. and Chen, H. and Sun, M. and Poor, H. Vincent and Schotten, H. D.},
  title   = {Matched and {Euclidean}-Mismatched Decoding on {Fourier}-Curve Constellations With Tangent Noise},
  journal = {IEEE Commun. Lett.},
  year    = {2026},
  volume  = {30},
  pages   = {2510--2514},
  doi     = {10.1109/LCOMM.2026.3710711}
}
\end{document}